\documentclass[%
 reprint,
 amsmath,amssymb,
 aps,
 prb
]{revtex4-2}

\usepackage{graphicx}
\usepackage{dcolumn}
\usepackage{bm}
\usepackage{textgreek}
\usepackage[utf8]{inputenc}
\usepackage[LGR,T1]{fontenc}
\usepackage{etoolbox}
\usepackage{hyperref}
\usepackage{caption}
\usepackage{subcaption}
\usepackage{setspace}
\usepackage{braket}
\usepackage{multirow}
\usepackage{tabularx}
\usepackage{siunitx}
\usepackage{color}
\usepackage[normalem]{ulem}
\usepackage{orcidlink}

\hypersetup{colorlinks=true,linkcolor=blue,filecolor=gray,urlcolor=blue,citecolor=blue}
\newcommand{\angstrom}{\mathrm{\mathring{A}}}
\DeclareUnicodeCharacter{2212}{\textendash}

\begin{document}

\preprint{APS/123-QED}

\title{Unified spin–fermion description of spiral magnetic order and altermagnetic splitting in the Eu$TX$ materials family}
\author{Rishi Rao}
\email[]{rrao1@bnl.gov}
\author{Niraj Aryal\,\orcidlink{0000-0002-0968-6809}}
\email[]{naryal@bnl.gov}

\affiliation{ 
Condensed Matter Physics and Materials Science Division, Brookhaven National Laboratory, Upton, NY 11973, USA
}%

\date{\today}

\begin{abstract}
The rich magnetic phase diagram and topological transport properties of the Eu$TX$ materials family provide a promising avenue to study the interplay of electronic structure, topology and magnetism. Materials such as EuAuSb, EuCuAs and EuCuSb were found to have non-collinear helical magnetic ordering and Dirac-like states, with EuAuSb in particular predicted to host  interaction-induced reconstruction of the Fermi surface reminiscent of $p$-wave altermagnetism. Here we investigate the complex interplay of electronic structure and magnetism within this materials family by constructing  a minimal, symmetry-enforced, spin-fermion model starting from first-principles density functional theory calculations. The coupling between conduction $TX$ electrons and magnetic Eu moments is represented by a tensor-valued non-local Kondo exchange within a single-$Q$ spiral ansatz. We find that by including symmetry-allowed antisymmetric terms in the exchange tensor, we recover a rich magnetic phase diagram containing experimentally observed in-plane and out-of-plane spiral orderings with tunability as a function of antisymmetric exchange and chemical potential. We observe a correlation between effective antisymmetric exchange and $X$-atom spin-orbit coupling strength. Our results further indicate altermagnetic spin-splitting  within this materials family, with tunability via chemical substitution of the $X$ atom. We predict that each of the spiral magnetic states within this materials family displays large momentum-dependent spin-splitting when moving away from the $k_x$-$k_y$ plane, with the largest splitting displayed by the 90$^\circ$ helical state of EuCuAs. Our work provides a new avenue for understanding the interplay between magnetic ordering, topological bands, and altermagnetism in this family of magnetic Dirac materials.
\end{abstract}

\maketitle

\section{Introduction}
The interplay between localized magnetic moments and conduction electrons has long been studied in condensed matter physics, dating back to the work of Zener and Anderson \cite{introZener1951,introAnderson1961}. Rich feedback effects from such interplay can generate exotic magnetic orderings, including non-collinear, canted, and topological spin textures, as well as introduce partial Fermi-surface gaps and momentum-dependent band splittings \cite{introPaul2021,introAraki2020}.

Interest in this direction has been renewed in recent years, driven in part by two promising material classes: magnetic topological materials and altermagnets \cite{introBernevig2022,introSong2025}. In the former, exchange-coupling of spin-textures to Dirac-like bands may lead to gap formation and nontrivial momentum space topology, exposing a route to control electronic topology and transport responses via magnetism \cite{introHurst2015,introFert2017,antiferrospintronics_Smejkal_NatPhys2018,euznsbAryal2022}. Enhancement of Berry-curvature effects due to this coupling magnify the Dzyaloshinskii-Moriya (DM) interaction, inducing slowly varying magnetic textures such as helices and skyrmion lattices \cite{introFreimuth2013,introNikolic2021}. In altermagnets, related interactions can produce momentum-dependent spin splittings, lifting Kramers degeneracy and inducing anomalous transport responses \cite{introSmejkal2022}. These properties can be exploited for next generation spintronic devices by taking advantage of the time-reversal symmetry breaking properties without the stray fields generated by ferromagnets \cite{introFu2025,introHan2026}

In this context, the Eu$TX$ family ($T\in\{\mathrm{Cu,Ag,Au}\}$ and $X\in\{\mathrm{P,As,Sb,Bi}\}$) provides a novel class of materials displaying both these effects within a unified framework. These materials exhibit Dirac-like band features near the Fermi surface, host remarkably rich magnetic phase diagrams, and contain additional hints of altermagnetism~\cite{EuCuSb_PRB_2020, EuAgAs_PRB_2021, EuAgAs_PRB_2021_DFT, EuAuAs_PRB_2022, EuCuP_EuCuAs_PRM_2023, EuCuP_JAC_2023, EuCuAs_JACS_2023, EuCuBi_PRB_2023, eucuasSoh2024, euausbRam2024, euausbSubhankar2024, EuCuSb_PRB_2025}.

Several recent results make this family particularly compelling. EuCuAs develops a planar helical magnetic structure below $T_N \approx 14.5$ K, which could potentially induce Weyl nodes in the electronic structure~\cite{EuCuAs_JACS_2023}. EuAuSb similarly hosts ferromagnetic Eu layers arranged in an incommensurate helical structure with an interlayer rotation close to $120^\circ$~\cite{euausbSears2025}. EuAgAs has been identified as an antiferromagnetic Dirac semimetal with a large topological Hall response in its magnetically ordered state~\cite{EuAgAs_PRB_2021}. The coexistence of similar crystal structures and qualitatively different magnetic orders indicates that a minimal but material-informed model could help identify the microscopic control parameters governing the entire family.

Motivated by these prior works and the remaining theoretical gap, we develop a unified spin--fermion model for the Eu$TX$ materials. Starting from density-functional-theory calculations, we construct a compact, symmetry-respecting tight-binding model that captures the relevant low-energy Fermi-surface topology and orbital character. We then couple this electronic model to classical Eu moments through an effective tensor-valued Kondo exchange and determine the magnetic ground state by optimizing the ground-state energy with respect to the spin configuration within a single-$\vec{Q}$ spiral ansatz.

We find that, within the spin-fermion framework, isotropic exchange alone is not sufficient to stabilize the experimentally observed helical states with propagation along the $c$ axis. By contrast, a symmetry-compatible antisymmetric component of the exchange tensor produces a rich magnetic phase diagram containing the experimentally relevant spiral orderings of EuAuSb and EuCuAs. 
By including this effective antisymmetric term, we are also able to reproduce the spin-splitting observed within DFT for 2 non-collinear helical states. 
Additionally, we find that each of the spiral magnetic states within this materials family displays altermagnetic splitting with the largest momentum-dependent spin-splitting present when moving away from the $k_x$-$k_y$ plane.
Our results identify antisymmetric spin-fermion exchange as a minimal mechanism for stabilizing these phases and provide a framework for studying the relationship among magnetic order, electronic topology, and altermagnetism across the Eu$TX$ family.

\begin{figure*}[htb]
\centering
\includegraphics[width=1.0\textwidth]{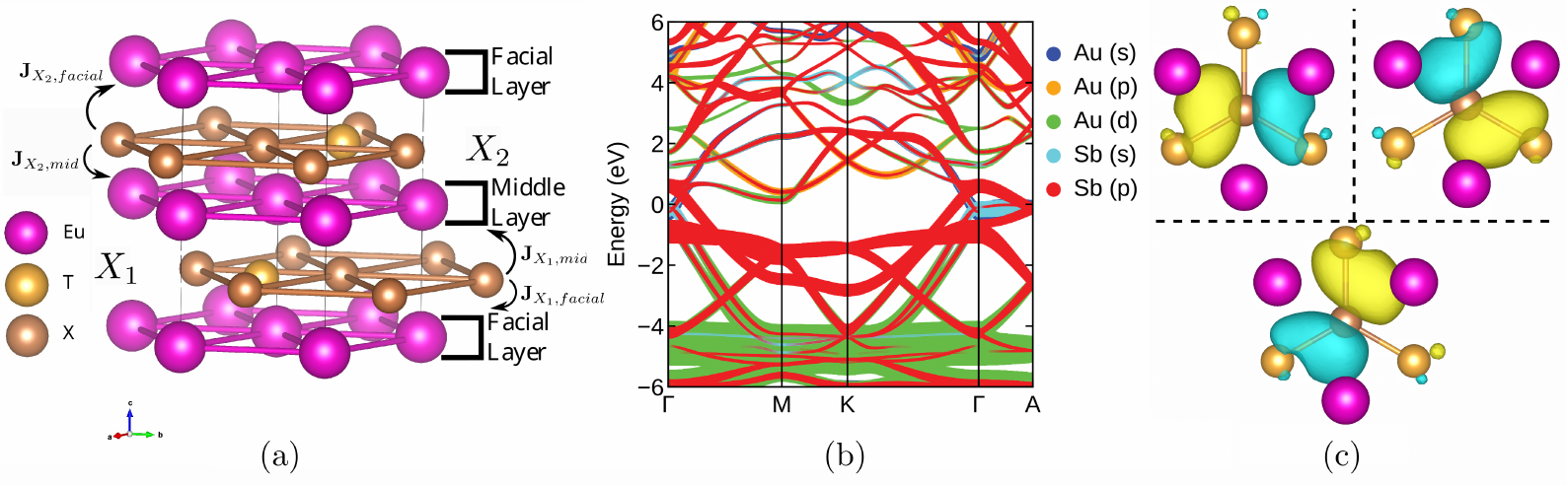}
\caption{(a) Unit cell of Eu$TX$. Purple atoms are Eu, light gold atoms are transition metals ($T$ = Cu, Au, Ag) and dark gold atoms are pnictogen elements ($X$ = P, As, Sb, and Bi). Hexagonal planes of Eu and $X$ are shown, with the facial and middle Eu layers labeled. Exchange parameter labels are marked by arrows showing exchange coupling of a $X$ layer to an Eu layer. (b) Fat band projection of each orbital onto the DFT bandstructure near the Fermi level for EuAuSb. Contributions to the Fermi level are dominated by the Sb-$s$ and $p$ electrons. (c) Charge density of the 3 $sp^2$ orbitals centered on a single $X$ atom as viewed along the $c$ axis. Purple atoms are Eu, light gold atoms are $T$ and dark gold atoms are $X$. 
}
\label{fig:struct_dftbs_wanorbs}
\end{figure*}

\begin{figure*}[htb]
\centering
\includegraphics[width=0.95\textwidth]{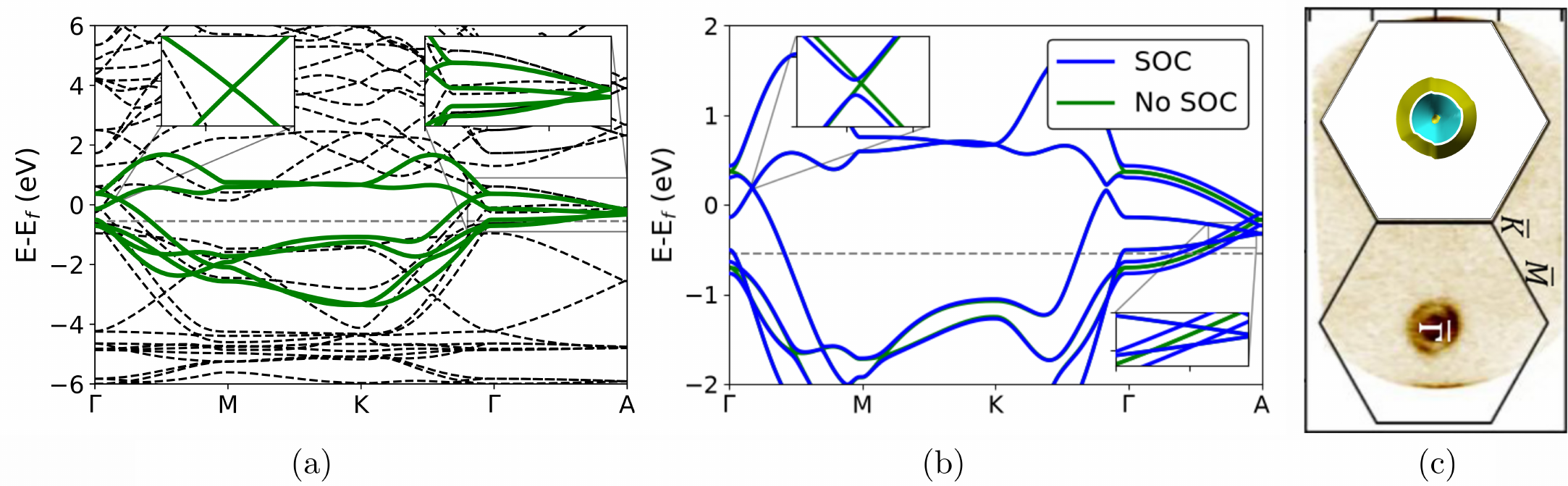}
\caption{(a) Bandstructure of NN and NNN symmetrized tight-binding Hamiltonian (green) without on-site SOC superimposed on top of the full DFT bandstructure (Dashed black lines). (b) Comparison of bandstructure with (blue) and without (green) on-site SOC. Dashed grey line indicates Fermi level shift in order to match ARPES measured electron and hole pockets for both (a) and (b). (c) Fermi surface comparison between our tight binding model (top) and results measured by ARPES (bottom) for EuAuSb in Ref. \cite{euausbYao2026}. The Fermi surface for the tight binding model is shown with a Fermi level shift of -550 meV.
}
\label{fig:socbs_and_fs}
\end{figure*}

\section{Models and Methods}

\subsection{Methods}
Density Functional Theory (DFT) calculations were carried out for all \textit{ab}-\textit{initio} results using the Vienna Ab-Initio Simulation Package (VASP) \cite{vaspKresse1996,vaspKresse1999} with a plane-wave cutoff of 500 eV and a Perdew-Burke-Ernzerhof (PBE) exchange-correlation functional within the generalized gradient approximation (GGA) \cite{vasppbePerdew1996}. A $\Gamma$-centered k-point mesh of 9$\times$9$\times$4 was used for self-consistent field convergence, and a $\Gamma$-centered mesh of 27$\times$27$\times$12 used for Fermi surface calculations. The localized nature of the Eu 4\textit{f}-orbitals were accounted for by the addition of a rotationally invariant Coulomb interaction term within the GGA+\textit{U$_\mathrm{eff}$} formalism \cite{vaspldauDudarev1998}, with \textit{U$_\mathrm{eff}$}=6 eV in accordance with previous first-principles calculations for similar systems \cite{euznsbAryal2022,euausbSears2025,euausbYao2026}. 
A non-magnetic tight-binding model was created through wannierization of the DFT Hamiltonian using the Wannier90 software package \cite{wannierArash2014}. The Bloch wavefunctions were projected onto Hydrogen-like $sp^2$ Wannier orbitals around each X atom, disentangling the wavefunctions within an energy window of -10eV to 4eV around the Fermi level and keeping the states lying within -0.8eV to 0.7eV around the Fermi level unchanged \cite{wfSouza2001}. 100 disentanglement steps and 100 spread minimization steps were run to get a sufficiently localized Wannier basis set. While the spread minimization and disentanglement procedures shift the Wannier centers, we manually shift them back to their original positions. Symmetrization of the non-magnetic tight-binding Hamiltonian was handled using the TBmodels code \cite{wanGresch2018}. The autodifferentiation feature of the PyTorch package \cite{torchPaszke2019} was then used to optimize the resulting symmetrized tight-binding model toward the DFT Fermi surface. Symmetry operations for the magnetic state were obtained using the IrRep package \cite{irrepIraola2022}. Spin projection onto DFT bandstructure was plotted using the PyProcar package \cite{pyprocarHerath2020,pyprocarLang2024}.

\subsection{Model Hamiltonian}
Within the Eu$TX$ system, there are 2 interpenetrating trigonal layers of $p$-orbital $X$ atoms, offset by half a unit cell vector in the $z$ direction as shown in Fig.~\ref{fig:struct_dftbs_wanorbs}(a). Between the $X$ layers live trigonal layers of Eu atoms, together forming an effective honeycomb lattice when projected into the $xy$ plane of the $TX$ layer. Within our treatment, conduction electrons from each $X$ atom couple with the 6 closest Eu moments, 3 from the layer above and 3 from the layer below. We choose to label the lower conduction layer as $X_1$ and the upper conduction layer as $X_2$ within the unit cell. We construct an effective spin-fermion model based on these interactions between the itinerant $X$ conduction electrons and localized moments of the Eu layers. Our model consists of tight binding and double-exchange terms \cite{modelDagotto2003,modelXu2023}, with a Hamiltonian given by
\begin{equation} \label{eq:1}
    H = \sum_{i,j,\tau,\tau',\sigma} t^{\tau,\tau'}_{i,j} c_{i,\tau,\sigma}^\dagger c_{j,\tau',\sigma} + \sum_{i,\tau,\delta} J_{\delta,\tau} (\vec{S}_{i,\delta} \cdot \vec{\sigma}_{\alpha\beta}) c_{i,\tau,\alpha}^\dagger c_{i,\tau,\beta}
\end{equation}
where $i$ and $\tau$ denote the unit cell and site-orbital indices respectively and $t^{\tau,\tau'}_{i,j}$ are the hopping terms between sites ($i$, $j$) and orbitals (${\tau,\tau'}$). Similarly, $J_{\delta,\tau}$ is Kondo coupling between itinerant electrons and Eu magnetic moments, $\vec{{\mathbb{S}}}_{i,\tau} = c_{i\tau\alpha}^\dagger \sigma_{\alpha\beta} c_{i\tau\beta}$ is the spin operator for the itinerant electrons, $\vec{S}_{i,\tau,\delta}$ is the classical spin vector for the localized Eu 4\textit{f} magnetic moments and $\delta$ denotes the nearest Eu magnetic moments neighboring a conduction site $i$. Coupling strength in principle can be distinct depending on the specific layer under consideration. Here we consider $J_{\delta,\tau}$ to be diagonal in orbital space and isotropic, and set $J_{\delta,\tau} = J_K$. 

The first term in Eq~\eqref{eq:1} represents the tight-binding portion of the Hamiltonian, created from wannierization of EuAuSb. The electronic structure of the Eu$TX$ family is generally similar up to a Fermi level shift, as shown in Fig.~S4 of the Supplemental Material~\cite{supp}, which permits construction of a tight-binding model from a single member of the family with broad applicability. 

The near Fermi-level physics is dominated by the $X$-$s$ and $X$-$p$ orbitals as shown in Fig.~\ref{fig:struct_dftbs_wanorbs}(b) for the representative EuAuSb system. Given the triangular nature of the $TX$ plane and this dominant orbital contribution, we choose a basis set of Hydrogen-like $sp^2$ Wannier orbitals centered on the X atoms since these orbitals have the requisite C$_3$ symmetry. A charge density isosurface of the $sp^2$-1 orbital is displayed in Fig. \ref{fig:struct_dftbs_wanorbs}(c). 

Contribution from $T$ atom $d_{xy}$ and $d_{x^2-y^2}$ orbitals are weakly present near the Fermi-level, which can be captured by the extension of charge density to near the T atoms during Wannierization. The bandstructure obtained from this localized basis set matches the DFT results well, but with extremely long-range hopping parameters that introduce undesirable complexity. Trimming out parameters with magnitude less than 0.01 eV still yields 1229 parameters with hopping distance up to 28 $\angstrom$, while greatly reducing the quality of the fit.

Instead we utilize the symmetric nature of our basis set while restricting the hopping parameters to nearest and next-nearest neighbors only. The nearest neighbors all lie in the $X$ plane, creating a hexagon around the central $X$ site, while the next-nearest neighbors are out of plane hoppings between $X$ layers. We symmetrize the Hamiltonian based on the symmetries of the $sp^2$ orbitals and spacegroup of the lattice, obtaining 6 independent terms for the nearest neighbors, 4 terms for the out of plane hoppings, and 2 on-site terms. These 12 parameters fully describe the tight-binding portion of our Hamiltonian while preserving time-reversal and spacegroup symmetries. Unfortunately, by performing this procedure the quality of our fit to the original DFT bandstructure is severely reduced. To remedy this, we perform a post-processing step using auto-differentiation to optimize the tight-binding parameters towards better agreement with the DFT Fermi-surface while retaining the full spacegroup symmetry, as detailed in Appendix~\ref{app:bandfitting}. Shown in Fig.~\ref{fig:socbs_and_fs}(a) is the agreement of our optimized bandstructure with that obtained by DFT. The parameters required to reproduce our model have been included in the Supplemental Material~\cite{supp}.

We include on-site spin-orbit coupling (SOC) through an atomic $H_\mathrm{SOC}=\lambda\mathbf{L}\cdot\mathbf{S}$ term within our tight-binding Hamiltonian.
We estimate the value of $\lambda$ to be 0.1313 eV.
Since spin-spaces are decoupled within this form of on-site SOC, as detailed in Appendix~\ref{app:soc}, the Kramers degeneracy between up and down spins is preserved. Fig.~\ref{fig:socbs_and_fs}(b) shows the bandstructure with and without on-site SOC term. Addition of SOC has the effect of gapping out the Dirac point along $\Gamma \rightarrow M$ as well as breaking various degeneracies along the high symmetry lines. This can be seen in the insets of Fig.~\ref{fig:socbs_and_fs}(b) where the Dirac point shows a modest gap and the degeneracy along the $\Gamma\rightarrow A$ direction is broken. The gap is present within the DFT bands as well, albeit much larger, which is likely due to the larger spread of the original Wannier functions compared to our truncated representation and potentially due to contributions from off-site spin-orbit hopping \cite{socChadi1977,socKurita2020}. We have tested inclusion of off-site SOC with both Kane-Mele \cite{kmsocKane2005} and Rashba forms but found no significant change in our results and choose not to include off-site SOC in further analysis. 

Comparison of the Fermi surface from our tight-binding model with that measured by ARPES for EuAuSb is shown in Fig.~\ref{fig:socbs_and_fs}(c). By shifting the Fermi level down 550 meV, we are able to reproduce the electron and hole pockets seen in the ARPES measurements. This is similar to what was done for the DFT calculations in Ref.~\cite{euausbYao2026}, where the DFT Fermi level was shifted by $\sim$400 meV. 

\section{Results}
Since we are primarily interested in the interplay of helical magnetic order and electronic structure, we define the magnetic moments using a single-$\vec{Q}$ spiral spin-ansatz. Eu-moments at site $\vec{R_i}+\vec{\delta}$ are represented by $\vec{S}_{i,\delta} = [\cos(\vec{Q}\cdot(\vec{R_i}+\vec{\delta})), \sin(\vec{Q}\cdot(\vec{R_i}+\vec{\delta})), 0]$ where $\vec{Q}$ is the magnetic ordering vector defined in units of $2\pi/\alpha$ and $\alpha \in \{a,c\}$ depending on the direction under consideration. Eq.~\eqref{eq:1} then transforms into a tridiagonal representation in momentum space 
\begin{equation} \label{eq:7}
    H = H_0 + \sum_{k,\tau,\delta} J_{\delta,\tau}e^{i\vec{Q}\cdot(\vec{\delta}-\vec{\tau)}} c_{k,\tau,\downarrow}^\dagger c_{k+Q,\tau,\uparrow} + h.c. 
\end{equation}
where $H_0$ is the tight binding model Hamiltonian in $k$-space, $\tau$ is the orbital position, and $\delta$ is the position of the magnetic moment.
It is enough to consider only the $(\vec{k},\tau,\downarrow)$ and $(\vec{k}+\vec{Q},\tau,\uparrow)$ states as spin sectors are not coupled in $H_0$ due to spin-orbit coupling acting only through $L_zS_z$. Through $k$ summation, a shift of a finite $\vec{Q}$ vector maps every point in the $\vec{k}+\vec{Q}$ sector back to a $k$ within the Brillouin zone. We then perform a search for the lowest energy ordering vector using exact diagonalization.   

\enlargethispage{\baselineskip}
\subsection{Why Isotropic Exchange Fails}
First the effects of isotropic exchange coupling were explored to determine if isotropic exchange alone could drive spiral order. Within the spin-fermion framework, this is defined as setting $J_{\delta,\tau}$ in Eq.~\eqref{eq:1} and \eqref{eq:7} to be constant. Previous analysis on the double-exchange model has shown instability of the ferromagnetic state to spiral order \cite{fminstabAzhar2017} for the case that conduction electrons and magnetic moments inhabit the same site. We indeed find spiral order present within our model when forcing conduction electrons from $X$ to interact with only a single Eu moment, and assuming isotropic exchange coupling. This description is incomplete for the Eu$TX$ system however, given the equidistant separation of multiple Eu moments to a single $X$ atom. When considering a more realistic description where $X$ conduction electrons interact with each of the nearest Eu moments, we find only ferromagnetic order for all $J$ values, without any of the rich spiral magnetic ordering typically observed within this materials family.  Due to the lack of spiral ordering found within an isotropic description, we find it necessary to introduce a anisotropic exchange terms to the Hamiltonian. In Appendix~\ref{app:singlebandargue}, we expand upon why this may be the case for this lattice geometry in particular.  

\subsection{Antisymmetric Exchange}
Traditionally antisymmetric exchange is introduced between 2 magnetic ions, while here we have a situation where all effective interactions between magnetic ions are folded into exchange interactions between the magnetic and conduction layers. To introduce antisymmetric exchange within our framework, the normal Dzyaloshinskii–Moriya interaction (DMI) must be modified to act between the conduction electrons and magnetic ions. This has been done previously for the case of the periodic Anderson model in momentum space, where it was shown that hybridization of conduction electrons and localized moments in the presence of SOC can be decomposed into isotropic, symmetric anisotropic, and antisymmetric exchange terms \cite{sfmodXia1997,sfmodZarea2012,sfmodYambe2022}. 
Motivated by this, here we introduce a similar antisymmetric exchange term directly in real space as 
\begin{equation}
\label{eq:dmintham}
    H_{DM} = \sum_{i,\tau,\delta} D_\delta\hat{z}\cdot(\vec{S}_{i,\delta} \times \vec{\sigma}_{\alpha, \beta}) c^\dagger_{i,\tau,\alpha} c_{i,\tau,\beta}
\end{equation}
where $D_\delta$ gives the strength of the antisymmetric exchange coupling to a particular magnetic site $\delta$ and DM stands for Dzyaloshinskii–Moriya type interaction. 
We choose the DM vector to point in the $\hat{z}$ direction to match experimental results, as EuAuSb \cite{euausbYao2026,euausbSears2025}, EuCuAs \cite{eucuasMay2024,eucuasTong2014} and partially EuCuSb \cite{EuCuSb_PRB_2020} show easy-plane anisotropy in the $ab$ plane. 
Addition of Eq.~\eqref{eq:dmintham} to Eq.~\eqref{eq:1} leads to a tensor form of the exchange coupling, where the spin-fermion portion of the Hamiltonian can be written as 
\begin{equation}
    H_{SF} = \sum_{i,\tau,\delta} (\mathbf{J}_{\delta}\vec{S}_{i,\delta} \cdot \vec{\sigma}_{\alpha, \beta}) c^\dagger_{i,\tau,\alpha} c_{i,\tau,\beta}
    \label{eq:SFwithDM}
\end{equation}
with an exchange coupling matrix given by
\begin{equation}
\label{eq:jdelta}
    \mathbf{J_\delta} = \begin{bmatrix}
        J_K & -D_\delta  & 0 \\
          D_\delta & J_K & 0 \\ 
          0 & 0   & 0
        \end{bmatrix}
\end{equation}
The exchange tensor is applied directly to $\vec{S}_{i,\delta}$ is also dependent on the layer of the specific magnetic ion $\delta$ being considered, as shown in Fig.~\ref{fig:struct_dftbs_wanorbs}(a). This is due to the symmetry of the lattice within a magnetic phase, which enforces symmetry relations between the exchange tensors. We label the rotation matrix belonging to the symmetry operation that exchanges magnetic layers while keeping the conduction layers fixed as $R_1$. The rotation matrix of the symmetry operation mapping $X_1 \rightarrow X_2$ while exchanging magnetic layers is labeled as $R_2$. Taking the conduction layer $X_1$ as an example, the relationship between the exchange tensor coupling $X_1$ to the facial layer relates to that coupling $X_1$ to the middle layer as 
\begin{equation}
    \mathbf{J}_{X_1,\mathrm{mid}} = R_1 \mathbf{J}_{X_1,\mathrm{facial}} R_1^T
\end{equation}
The relationship between the exchange tensors of both conduction layers is linked via $R_2$ as 
\begin{equation}
    \mathbf{J}_{X_2,(\mathrm{fac/mid})} = R_2 \mathbf{J}_{X_1,(\mathrm{fac/mid})} R_2^T
\end{equation}
where directionality is preserved. From these symmetry operations, it is clear that we can define the coupling of $X_1$ to the facial layer and obtain the exchange tensors for all other couplings using these two rotation matrices. Here we take the symmetry operations from the commensurate $\vec{Q}=[0,0,2/3]$ phase, representing a 120$^\circ$ out-of-plane spiral. Other incommensurate phases or phases without the 120$^\circ$ rotation produce fewer symmetry operations and would therefore allow the enforced relationship between the exchange tensors. Exceptions to this are the completely antiferromagnetic and ferromagnetic phases, which would enforce that coupling tensors be diagonal. 
Application of these rotation matrices to Eq.~\eqref{eq:jdelta} lead to a transpose relationship between the two exchange tensors for a conduction site. This can be expressed as 
\begin{equation}
    \mathbf{J_\mathrm{facial}} = \mathbf{J_\mathrm{mid}^\mathrm{T}}
\end{equation}
which results in a final expression for each of the 4 relevant exchange tensors as 
\begin{equation}
\begin{aligned}
    & \mathbf{J}_{X_1,\mathrm{fac}} = \begin{bmatrix}
        J_K & -D  & 0 \\
          D & J_K & 0 \\ 
          0 & 0   & 0
        \end{bmatrix} = \mathbf{J}_{X_1,\mathrm{mid}}^T\\
    & \mathbf{J}_{X_2,\mathrm{mid}} = \mathbf{J}_{X_1,\mathrm{fac}} = \mathbf{J}_{X_2,\mathrm{fac}}^T
\end{aligned}
\label{eq:DMtensorsdef}
\end{equation}
A reduction to a simple diagonal exchange coupling can be made by considering complex exchange coupling constants within the momentum space picture. The relationship between the diagonal elements are then $J_\mathrm{mid} = J_\mathrm{facial}^*$, as detailed in Appendix~\ref{app:exchange}.
The validity of anisotropic superexchange has been considered previously for non-magnetic ions \cite{anisosupexChang2020}. Specifically, it was shown that non-magnetic ions could induce magnetic anisotropy through strong SOC. Our spin-fermion model therefore introduces the antisymmetric portion of the superexchange indirectly through DM-type interaction between conduction and magnetic layers. By adding this effective antisymmetric term, we are able to recover a rich magnetic phase diagram not available in the isotropic case.

\subsection{6 Band Model with antisymmetric exchange}
\begin{figure*}
\begin{subfigure}{.64\textwidth}
  \centering
  \includegraphics[width=1.0\linewidth]{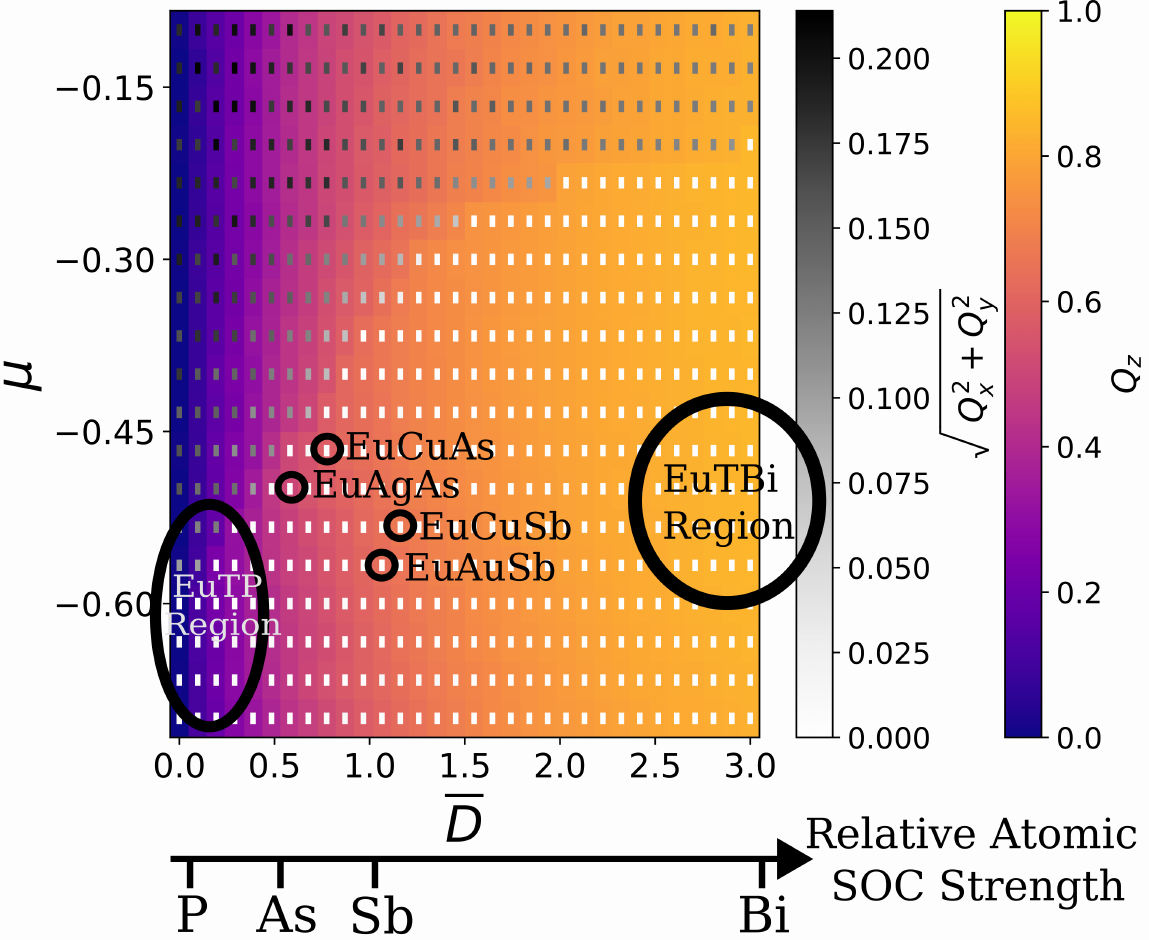}
  \caption{}
  \label{fig:2dsixband}
\end{subfigure}%
\begin{subfigure}{.36\textwidth}
  \centering
  \includegraphics[width=1.0\linewidth]{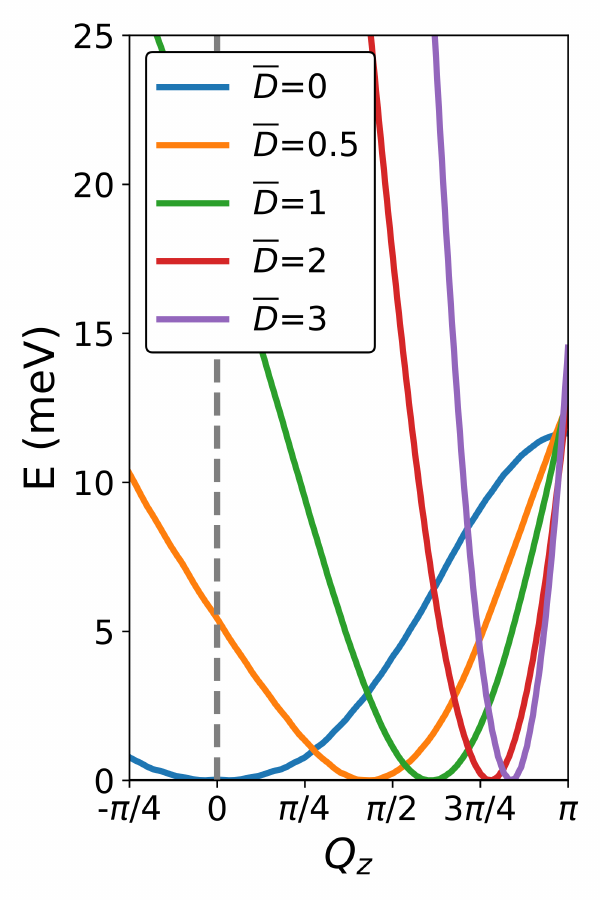}
  \caption{}
  \label{fig:1dsuxvabd}
\end{subfigure}
\centering
\caption{(a) Magnetic phase diagram showing the lowest energy ordering wavevector $\vec{Q}$ as a function of chemical potential $\mu$ and scaled DM interaction $\overline{D}=J_K D$. Background color indicates out-of-plane magnetic ordering vector component in units of $2\pi/c$, while black and white rectangles indicate total in-plane ordering component. Experimentally determined magnetic states for various members of the Eu$TX$ family are indicated by black circles. (b) Energy landscape of out-of-plane ordering for various values of scaled DM interaction $\overline{D}$. Chemical potential is fixed for each $\overline{D}$ value to -550 meV.}
\label{fig:sixband_DM_scan}
\end{figure*}

Experimentally, neutron diffraction experiments indicate a helical magnetic order with ordering vector $\vec{Q}$ along the $\hat{z}$ direction for EuCuAs \cite{eucuasSoh2024}, EuAgAs \cite{euagasSoh2026}, EuAuSb \cite{euausbSears2025}, and partially for EuCuSb \cite{EuCuSb_PRB_2020}. Both the EuTP and EuTBi have limited neutron scattering data available, however the magnetic state of the EuTP materials tend to show ferromagnetic ordering \cite{eucuasMay2024,euagpZhao2025} or long-range in-plane spirals \cite{euaupLaha2026} while EuTBi materials are thought to be either antiferromagnetic \cite{EuCuBi_PRB_2023,euagbiLiu2026} or display AFM ordering along the $\vec{b}$ crystollographic axis with varying moment size \cite{euaubiMoody2026}. To build a map from our spin-fermion model to the experimentally observed magnetic orderings, we fix $J_K=30$ meV and $\lambda_{SOC}=131$ meV while varying scaled DM interaction strength $\overline{D} = D/J_K$ and chemical potential $\mu$. The values of $J_K$ and $\lambda_{SOC}$ were chosen based on analysis of the Wannier Hamiltonian of EuAuSb. Energy is optimized against the magnetic ordering vector $\vec{Q}$ to determine what spiral-ordering, if any, exists at each point in the phase diagram. Shown in Fig.~\ref{fig:sixband_DM_scan}(a) are the results of this scan with the regions hosting experimentally measured magnetic orderings for each compound marked. We are able to induce out-of-plane spiral orderings by increasing scaled DM interaction strength, and are able to access FM and in-plane spiral order when DM interaction strength is near zero. EuTP and EuTBi sit on opposite ends of the phase diagram, while the finite ordering vectors of the EuTAs and EuTSb systems lie between them. A clear trend is observed with increasing X atomic number and DM interaction strength. Fig.~\ref{fig:sixband_DM_scan}(b) shows the energy landscape as a function of out-of-plane ordering $Q_z$ for various scaled DM interaction values. As DM interaction is increased, energy is minimized at sequentially larger $Q_z$ values, approaching $\pi$ as $\overline{D} \rightarrow \infty$. 

We interpret the dependence of X atomic number on effective DM interaction strength as indicative of the SOC strength of the X atom under consideration. Recent results for computed atomic SOC values from DFT \cite{atomicsocGautam2022} indicate that Sb has twice the atomic SOC strength of As. Bi has 3 times the effective SOC strength of Sb, while P sits at 1/10. This matches well with the observed $\overline{D}$ interaction strength required to reproduce the experimentally observed helical magnetic orderings, as EuCuAs and EuAgAs require half the DM interaction strength of EuAuSb and EuCuSb. The AFM ordering of the EuTBi compounds fit well within our model, as the large atomic SOC strength of Bi would indicate a large $\overline{D}$ and would push EuCuBi far to the right within our phase diagram. The EuTP magnetic moments are either in purely the ferromagnetic ground state or are comprised of long-range spirals with in-plane ordering vectors, both of which are represented in our phase diagram at low $\overline{D}$ values corresponding to the P atom's low effective SOC. 

Here we use atomic SOC strength as a proxy for non-local SOC strength. We interpret the dependence of antisymmetric exchange on X atom SOC strength as a folding of the non-local SOC interaction into this superexchange mechanism between the conduction and magnetic layers, driving the out-of-plane spiral ordering within this materials family.

\subsection{2-Band Model with antisymmetric exchange}
\begin{figure} 
    \centering
    \includegraphics[width=1.0\linewidth]{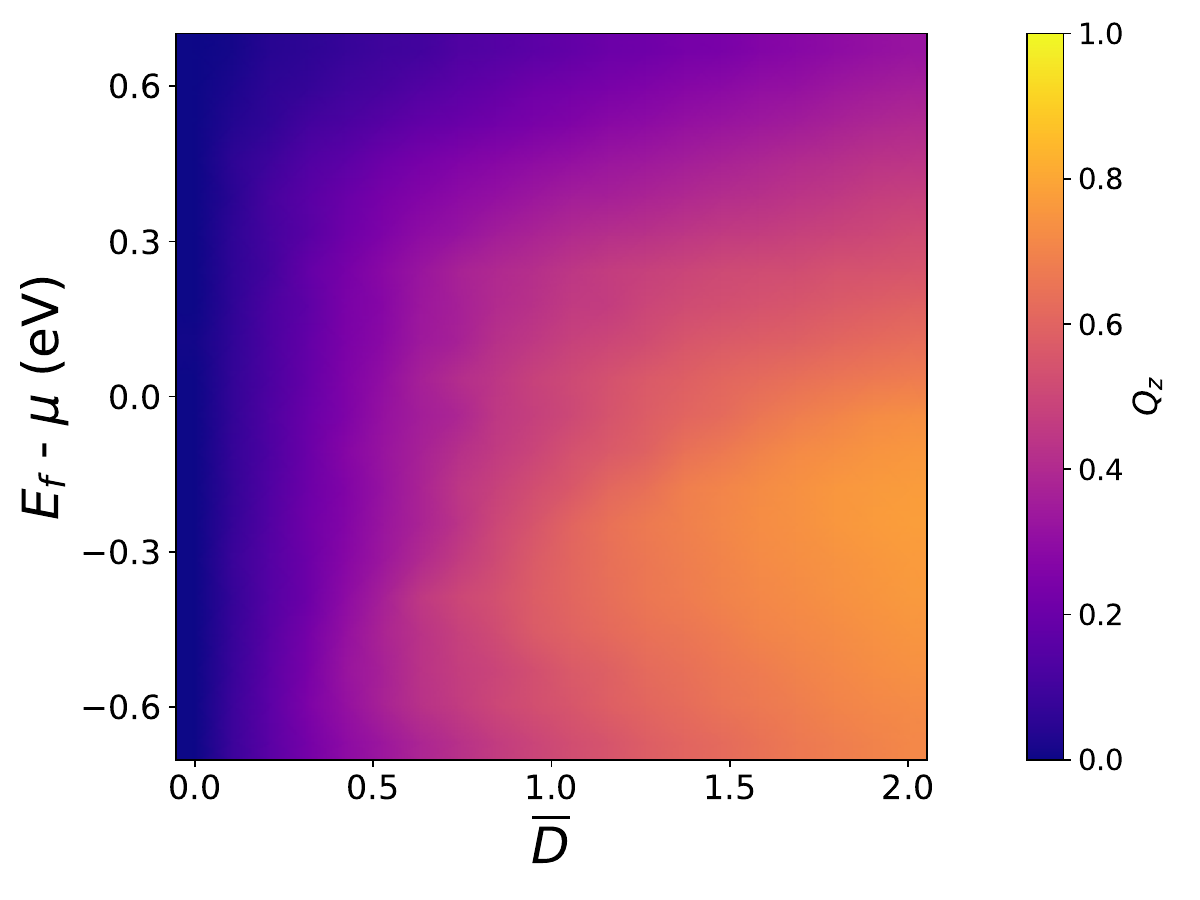}
    \caption{Scan of phase diagram of two band model as a function of chemical potential $\mu$ and scaled DM interaction strength $\overline{D}$, where $D=J_K\overline{D}$. No finite in-plane spiral ordering vector was measured, meaning in-plane spiral ordering is zero throughout this phase diagram.}
    \label{fig:twoband_DM_scan}
\end{figure}

\begin{figure*}[htb]
\centering
\includegraphics[width=0.98\textwidth]{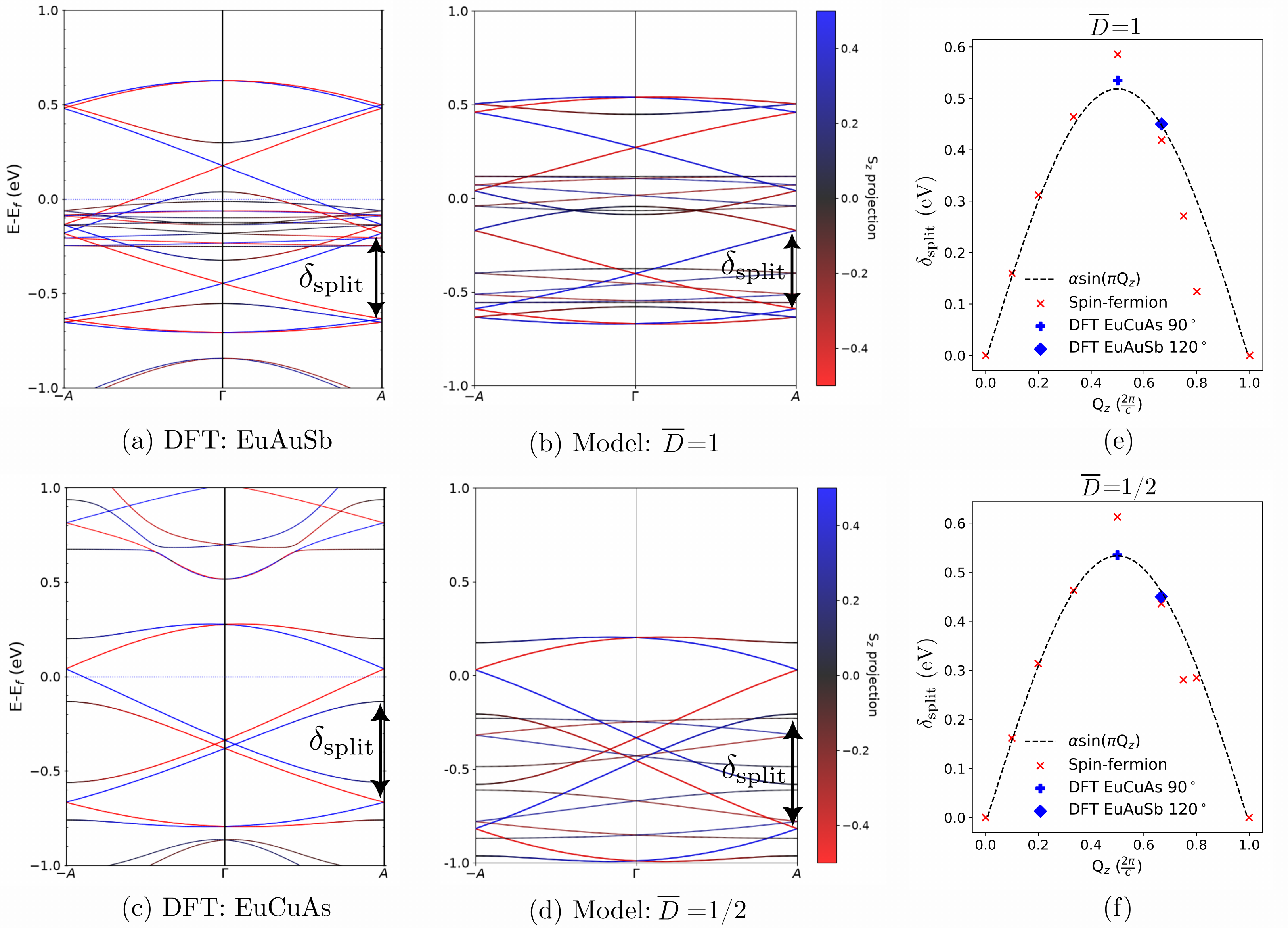}
\caption{(a)-(d) S$_z$ spin projection onto bandstructure along $-A \rightarrow \Gamma \rightarrow A$, with up spin component shown in blue and down spin in red. (a) DFT+U bandstructure of EuAuSb and (b) bandstructure of spin-fermion model with $\overline{D}=1$, both within the 120$^\circ$ out-of-plane spiral phase with $\vec{Q}=[0,0,2/3]$. (c) DFT+U bandstructure of EuCuAs and (d) bandstructure of spin-fermion model with $\overline{D}=1/2$, both within the 90$^\circ$ out-of-plane spiral phase with $\vec{Q}=[0,0,1/2]$. All calculations were performed without SOC. (e \& f) Dependence of spin-splitting at the A point as a function of  $Q_z$ for (e) $\overline{D}=1$ and (f) $\overline{D}=1/2$. Bands used for spin-splitting estimation $\delta_\mathrm{split}$ are shown by double sided arrows in (a)-(d). The DFT-calculated values for EuAuSb and EuCuAs are shown by blue markers.}
\label{fig:altmagsplit}
\end{figure*}

We attempt also to reduce our system to an effective two-band model. The model parameters comprise just the in-plane nearest neighbors with hopping strength of $t_1=1/4$, out of plane nearest neighbors with hopping of $t_2=1/9$ between X conduction atoms, and the onsite term, corresponding to the Fermi level within the model, is given as $E_f=-6t_1$ with only 1 orbital assigned to each X atom. The unit cell is still that of a hexagonal lattice, with $c/a=2$. We do not include on-site SOC, as it was found to have a negligible impact on the lowest energy magnetic state, but do include both the isotropic and anistropic portion of the exchange tensor. This simplified description qualitatively reproduces the phase diagram of the full six-band model with a roughly similar ratio of antisymmetric exchange to Kondo coupling. Shown in Fig. \ref{fig:twoband_DM_scan} is the scan of the phase diagram as a function of DM interaction strength D scaled relative to J as $\overline{D} = D/J_K$. $J_K$ is also scaled relative to the in-plane hopping strength as $J_K/t_1=0.1$. We are once again able to recover all out-of-plane spiral ordering vectors. While the whole phase diagram qualitatively resembles that of the six-band model, lowering effective antisymmetric exchange strength to zero no longer produces in-plane spiral ordering. It does however provide a simplified description that can capture the out-of-plane helical spiral ordering of this system.

\subsection{Altermagnetic Splitting}
The concept of altermagnetism has recently been extended to include non-collinear spin configurations \cite{altermagCheong2024,altermagCheong2025}. Previous works have indicated that altermagnetic spin-splitting may be present within the EuAuSb system when in the 120$^\circ$ helical magnetic state \cite{euausbSears2025} or the A-type antiferromagnetic phase (A-AFM) \cite{euausbSubhankar2024}, characterized by ordering vectors $\vec{Q} = [0,0,2/3]$ and $\vec{Q} = [0,0,1]$ respectively. However, symmetry analysis of each magnetic state shows that commensurate spiral ordering phases break inversion or inversion and time reversal symmetry, while the A-AFM phase breaks only time reversal symmetry. Given the fully compensated nature of both the spiral and A-AFM phases, this opens the possibility of altermagnetism in any of the single-$\vec{Q}$ spiral states, including $\vec{Q}=[0,0,1]$, except for the pure ferromagnet. We examine the S$_z$-projected bandstructure within our spin-fermion model and compare this to the results of a non-collinear DFT calculation without spin-orbit coupling to determine the altermagnetic spin-splitting due to spiral order within this system. Since our spin-fermion model captures some SOC effects through the off-diagonal elements in the exchange tensor, DFT is needed to confirm the presence of spin-splitting in the absence of SOC. 

Shown in Fig.~\ref{fig:altmagsplit}(a) is the S$_z$ spin projection onto the DFT bandstructure of EuAuSb within the commensurate $\vec{Q}$=[0,0,2/3] spiral state without SOC. The $Q_z=2/3$ state falls within the $P6_5'22'$ magnetic spacegroup, marking it as a type-II altermagnet with both odd and even order anomalous Hall effect (AHE) within the classification scheme of Ref.~\cite{altermagCheong2024}. Clear altermagnetic splitting of the bands is present from $\Gamma \rightarrow A$. We obtain a similar splitting in Fig.~\ref{fig:altmagsplit}(b) for our spin-fermion model with $\overline{D}=1$ and no atomic SOC. There is an absence of splitting within the model Hamiltonian description when $k_z=0$ as shown in Fig.~S5 of the Supplemental Material~\cite{supp}, although we do see minor altermagnetic splitting of the S$_x$ component within the $k_z=0$ DFT derived Fermi surface consistent with Ref.~\cite{euausbSears2025}. Both calculations indicate the largest S$_z$ component splitting occurs when moving out of the $k_x-k_y$ plane in the $\Gamma\rightarrow A$ direction. 
Fig.~\ref{fig:altmagsplit}(c) and (d) show a similar comparison of the DFT-derived bandstructure of EuCuAs, known to develop a 90$^\circ$ helical state \cite{eucuasSoh2024}, and the bandstructure of our spin-fermion model, both within the $Q=[0,0,1/2]$ state. The observed spin-splitting and overall dispersion match quite well for the bands containing large S$_z$ polarization. The energy difference of the spin-split bands at the A point, indicated by $\delta_\mathrm{split}$ in Fig.~\ref{fig:altmagsplit}(a)-(d), match well between our model results and DFT calculations but suggest that $\delta_\mathrm{split}$ may depend on the ordering vector $\vec{Q}$. 

Given the low computational cost of simulating large supercells within our spin-fermion treatment, we investigate the altermagnetic splitting as a function of out-of-plane ordering vector $Q_z$, as shown in Fig.~\ref{fig:altmagsplit}(e) and (f). Altermagnetic splitting $\delta_\mathrm{split}$ was defined as the energy difference of the 2 most pure S$_z=\pm1/2$ bands at the A point, both originating from the same energy at the $\Gamma$ point, between -0.3 and -0.7 eV and initially linearly dependent on $k_z$. An example of the bands used for the $\vec{Q}=[0,0,2/3]$ spiral state is shown by the arrows in Fig.~\ref{fig:altmagsplit}(a) and (b). A curve of the form $\delta_\mathrm{split} = \alpha\sin(\pi Q_z)$ was used for the fit, with $\alpha=0.528$ when D=J and $\alpha=0.545$ when D=J/2, as it provided the simplest curve while fitting the data well. The DFT-derived spin-splitting results for EuAuSb and EuCuAs within their respective experimentally measured phases match well with the fitted curves for the expected D values predicted by our phase diagram in Fig.~\ref{fig:sixband_DM_scan}(a). While S$_z$ splitting along the $\Gamma \rightarrow A$ direction is absent for the ferromagnetic and AFM-A states within our model, the AFM-A phase contains the correct symmetry breaking to host altermagnetism along off-high symmetry directions \cite{euausbSubhankar2024} while the ferromagnetic state shows S$_x$ component splitting within the $k_x$-$k_zy$ plane.

We find within our model that the splitting is maximized when $\vec{Q}$=[0,0,1/2] which suggests the 90$^\circ$ helical state found in EuCuAs may contain the largest altermagnetic splitting within this materials family. The 90$^\circ$ helical state falls within the $C_c2$ magnetic spacegroup, meaning it is a type-III non-collinear altermagnet with even-order AHE. It also further suggests that altermagnetic splitting can be controlled by chemical substitution, as the $X$ atom determines the lowest energy magnetic state.

\section{Discussion}
The introduction of antisymmetric exchange breaks the intrinsic $\vec{Q}$ and -$\vec{Q}$ symmetry of the lattice. However, this symmetry would be broken anyway when selecting out a particular chiral spin spiral. The equivalence of these 2 spiral orders is instead preserved with the additional requirement that $D\rightarrow -D$ when considering the opposite direction spiral state. The sign flip of the antisymmetric exchange term preserves the magnitude of the exchange coupling and is equivalent to a change in exchange coupling phase. 

We have also found 2 other methods of inducing out of plane spirals within this system, namely via layer-dependent real coupling, where real valued exchange coupling constants are defined separately for couplings to specific magnetic layers, and layer-dependent complex coupling where equal magnitude but opposite phase exchange constants are defined for couplings to each layer. Interestingly, the layer-dependent real-valued coupling was able to produce the correct magnetic phase at the expected Fermi level shift for both EuAuSb and EuCuAs when exchange constants were derived from DFT magnetic calculations with canted magnetization vectors. Additional details on the phase diagram generated by this sort of coupling is provided in the Supplemental Material \cite{supp} (see also references \cite{hybKirikoshi2026,eucuasSoh2024} therein). Unfortunately, as detailed in Appendix~\ref{app:symmetry}, this type of coupling is not allowed by the symmetry operations of the commensurate phases. Experimentally EuAuSb has a $\vec{Q}=[0,0,0.63]$ non-commensurate helical phase, but other members of the family show commensurate ordering and the difference in exchange coupling constants needed for spiral order is much larger than one would expect from slight symmetry breaking. The layer dependent conjugate exchange couplings also reproduce the correct phase without breaking the $\vec{Q}=-\vec{Q}$ symmetry, but is disallowed by the symmetry operations of the commensurate magnetic orderings. 

Layered opposite Rashba coupling, as recently implemented for twisted bi-layer graphene \cite{lorashbaZhai2022}, and which does not break inversion symmetry due to the sign flip of Rashba SOC strength when going from one layer to another was also tested. While the addition of this term did not induce any out of plane spiral phases, we leave open the possibility that Rashba SOC coupled with the RKKY interaction between Eu moments may induce effective antsymmetric exchange terms \cite{rkkyrashbaImamura2004, rkkyrashbaAmundsen2024}.

Previous work on the periodic Anderson model has shown that spin-dependent hybridization is responsible for the development of antisymmetric exchange terms \cite{sfmodYambe2022}. This spin-dependent hybridization arises from strong SOC effects, which would explain the apparent link between X atom SOC strength and scaled DM interaction strength found within our analysis.  We find that DFT fails to resolve the experimentally observed magnetic state of EuAuSb. Since hybridization between conduction electrons and localized moments is only approximately taken into account within DFT, this provides further evidence that spin-dependent hybridization driven by SOC drives spiral-order within the Eu$TX$ system. 

\section{Conclusion}
Here we have created a simplified symmetry-respecting 6-band model Hamiltonian description of the Eu$TX$ system based on a tight-binding model derived from EuAuSb plus an additional double exchange portion with included antisymmetric double exchange. We further introduce a 2-band model that qualitatively reproduces the magnetic phase diagram of the full 6-band model. We find that antisymmetric double exchange is required to induce out of plane spiral phases within this effective spin-fermion model. Consistent with the symmetry of 120$^\circ$ out of plane spiral phase, this form of antisymmetric double exchange creates a rich magnetic phase diagram when combined with the symmetric double exchange mechanism explored in previous spin-fermion models. By varying the chemical potential and antisymmetric exchange strength, we produce a phase diagram with all possible out-of-plane helical spiral orderings as well as long-range in-plane spiral orderings. We find a connection between the effective SOC strength of the $X$ atom and the strength of antisymmetric exchange strength required to match experimentally observed helical phases, implying spin-dependent hybridization driven by SOC as a mechanism for the out-of-plane spiral ordering commonly observed within the Eu$TX$ system. Altermagnetic spin-splitting of the bands is identified within both DFT and our spin-fermion model, with implications that spin-splitting is dependent on the magnetic ordering vector $\vec{Q}$ where the 90$^\circ$ helical magnetic state displays the largest splitting.

Our work motivates several future directions. Since the experimentally realized magnetic ordering vector is tied to the specific X atom and chemical potential, this opens the possibility of controlling altermagnetism within this materials family by chemical substitution. Exploring the Hall conductivity and resistivity across this materials family would be needed to confirm the presence of strong non-linear AHE. Future experimental analysis separating the anomalous Hall effect from the topological Hall effect to narrow down the response, along with magnon dispersion measurements and spin-resolved ARPES could reveal novel Altermagnetic states within this materials family~\cite{FeF2_magnons_Sear_PRL2026,EuSi_ARPES_Cheng_Nature2026}.
Other interesting future theoretical investigations would involve treating the full momentum-dependent hybridization between the itinerant X conduction electrons and localized Eu moments which would allow for the estimation of the effective antisymmetric terms from first-principles. 
Better incorporation of correlation-induced effects and full quantum treatment of the Eu moments may be required for such efforts.

\section{Acknowledgements}
This work was supported by the Early Career Research Program funding from the Basic Energy Sciences (BES) program of the United States (US) Department of Energy's (DOE) Office of Science, under Award No. DE-SCL0000027.

\section{Data Availability}
The data that support the findings of this article are not publicly available. The data are available from the authors upon reasonable request.

\appendix

\section{Band Fitting}
\label{app:bandfitting}
To recover the original bandstructure from this truncated model, we employ band fitting via autodifferentiation \cite{tbfitDick2025}. This involves optimizing the loss function 
\begin{equation}
    \mathcal{L} = \left|\left|\int_{IBZ} d^3k \left(\epsilon_{n}^{TB}(\vec{k}) - \epsilon_{n}^{DFT}(\vec{k})\right)^2\right|\right|
\end{equation}
where n is the band index and integration runs over the entire Irreducible Brillouin Zone (IBZ). Autodifferentiation provides an efficient route to fit the bands as it allows for the computation of numerically exact gradients. Our procedure is to optimize only the independent parameters, thereby preserving the symmetry relations of the original model, with our target being that the eigenvalues within the IBZ matches that of DFT. This allows us to both capture the Fermi surface accurately and maintain the features along high symmetry lines of the original DFT Hamiltonian. We optimize over 1350 independent k-points in the irreducible wedge of the Brillouin zone, as well as 350 points along the high-symmetry lines.

\section{On-site SOC calculation}
\label{app:soc}
We add on-site spin-orbit coupling (SOC) with an atomic-type SOC term. Specifically, we add 
\begin{equation} \label{eq:Hsoc}
    H_{SOC} = \lambda \mathbf{L}\cdot\mathbf{S} = \lambda \left( L_zS_z + \frac{1}{2}\left(L_+S_- + L_-S_+\right) \right)
\end{equation}
to our tight-binding Hamiltonian, where $\mathbf{L}$ is the angular momentum operator and $\mathbf{S}$ is the spin operator \cite{socBlume1962}. Since here we deal with $sp^2$ orbitals, we can decompose these into $p$ orbitals using the definition of angular functions from VASP, and further decompose the $p$ orbitals into their real spherical harmonics. The 3 $sp^2$ orbitals within VASP are defined as 
\begin{equation}
    \begin{aligned}
        & \ket{sp^2_1} = \frac{1}{\sqrt{3}} \ket{s} - \frac{1}{\sqrt{6}}\ket{p_x} + \frac{1}{\sqrt{2}} \ket{p_y} \\
        & \ket{sp^2_2} = \frac{1}{\sqrt{3}} \ket{s} - \frac{1}{\sqrt{6}}\ket{p_x} - \frac{1}{\sqrt{2}} \ket{p_y} \\
        & \ket{sp^2_3} = \frac{1}{\sqrt{3}} \ket{s} + \frac{2}{\sqrt{6}}\ket{p_x} 
    \end{aligned}
\end{equation}
From there, a simple application of the $sp^2$ orbitals onto Eq.~\eqref{eq:Hsoc} generates the matrix elements. Since there is no $p_z$ contribution to the $sp^2$ orbitals, there is no mixing of the spin spaces and up and down spins are kept separate. The only terms to survive are 
\begin{equation}
    \bra{sp^2_2, \uparrow}H_{SOC}\ket{sp^2_1, \uparrow} = \frac{i\lambda}{2\sqrt{3}} 
\end{equation}
\begin{equation}
    \bra{sp^2_3, \uparrow}H_{SOC}\ket{sp^2_1, \uparrow} = -\frac{i\lambda}{2\sqrt{3}} 
\end{equation}
\begin{equation}
    \bra{sp^2_3, \uparrow}H_{SOC}\ket{sp^2_2, \uparrow} = \frac{i\lambda}{2\sqrt{3}} 
\end{equation}
with down spin matrix elements simply being the negative of the up spin ones. 
We carry out SOC calculations within VASP and Wannier90 to build a spin-resolved Hamiltonian. We then subtract the non-SOC Hamiltonian to obtain the strength of the spin-orbit coupling. We find that $\lambda=0.1313$ eV.

\section{Single band model analysis}
\label{app:singlebandargue}
Without the introduction of anisotropic Kondo coupling between layers, out of plane spiral ordering is lost. This can be understood from the perspective of a single-band model with nearest neighbors interactions and an isotropic Kondo coupling $J_k$. Considering a system with hexagonal planes of Eu and X with a single conduction band placed on X, the Hamiltonian for this system is
\begin{equation}
    H(\vec{k}) = \Psi^\dagger_k \begin{bmatrix}
          t_{k} & V \\
          V^\dagger & t_{k+Q}
        \end{bmatrix} \Psi_k
\end{equation}
where $t_k$ are the $k$-space matrix elements and the basis is composed of $\Psi=(c_{k,\downarrow},c_{k+Q,\uparrow})$. We also define $V$ as 
\begin{equation}
    V = J_k\sum_\delta e^{iQ(\delta-\tau)}
\end{equation}
If we restrict the $\vec{Q} = [0,0,q]$, we can examine the total energy as a function of out-of-plane spiral order. Considering a facial and middle layer separated by an equal distance $1/2$ in the $z$ direction and an X atom with a single orbital sitting between them, our hybridization takes the form 
\begin{equation}
    V = 2J_K \cos(q/4) 
\end{equation}
The eigenvalues are then given by 
\begin{equation}\label{eq:eigvals}
    \epsilon_{\pm}(\vec{k}) = \frac{ t_k + t_{k+Q} \pm \sqrt{(t_k-t_{k+Q})^2 + 16J^2_K \cos^2(q/4)}  }{2}
\end{equation}
Here we consider zero temperature so that total energy is proportional to the integral over the Brillouin zone
\begin{equation}
    E(q) \propto \int_{BZ} d^3k (\epsilon_+ \Theta(\mu-\epsilon_+)+ \epsilon_-\Theta(\mu-\epsilon_-))
\end{equation}
where $\Theta$ is the Heaviside function and $\mu$ is the chemical potential. If we consider the case of half-filling, a situation close to that of our original tight binding model, then $\epsilon_+$ disappears and we are left with an integral over $\epsilon_-$. The terms outside the square root give an unimportant constant since $\vec{Q}$ merely shifts the entire Brillouin zone and $t_k$ is periodic. We then get 
\begin{equation}
    E(q) \propto -\int_{BZ} d^3k \sqrt{\left(\frac{t_k-t_{k+Q}}{2}\right)^2 + 4J^2_K \cos^2(q/4)} 
\end{equation}
The difference between $t_{k}$ and $t_{k+Q}$ is small for the majority of the Brillouin zone, leaving the $4J^2_K cos^2(q/4)$ term to dominate. Since this quantity is dependent only on out-of-plane ordering $q$, energy is minimized at $q=0$ and recovering any phase other than ferromagnetic requires an extremely small value of $J_K$.

With phase anisotropy between couplings where $J_{fac} = J_Ke^{i\delta_A/2}$ and $J_{mid} = J_{fac}^*$, we get a situation where the $|V|^2$ term becomes
\begin{equation}
    |V|^2 = J_K^2\cos^2\left(\frac{q + 2\delta_A}{4}\right)
\end{equation}
which biases towards ferromagnetic when $\delta_A=0$ and antiferromagnetic when $\delta_A=\pi$, with various out of plane spiral phases living in between.

\section{Symmetry operations within magnetic state}
\label{app:symmetry}
The symmetry operations within the magnetic state allow us to make exchange tensors from one conduction layer to another by rotation. In this study, we concentrate on the symmetry operations produced by the $Q=[0,0,2/3]$ out of plane spiral phase. Since this magnetic phase corresponds to a 120$^\circ$ out of plane rotation, and since our lattice is hexagonal, we find that it preserves the symmetry operations mapping conduction layers and magnetic layers to each other. The magnetic space group in this case is $P6_5'22'$ (179.164). 

Specifically, within the 120$^\circ$ out of plane spiral phase, we get 2 relevant symmetry operations: the first symmetry operation maps a magnetic layer and conduction layer to the magnetic and conduction layers directly above, while the second maps a magnetic layer to the one above but keeps the conduction layer in place. 

The first symmetry operation $\mathcal{S}_1$ is given by 
\begin{equation}
    \mathcal{S}_1 = \Theta\{C^{-1}_{6z}|\vec{c}/2\}
\end{equation}
which corresponds to a -60$^\circ$ rotation around the $z$ axis, a translation in the $z$ direction by half a unit cell, and a time reversal. 

The second symmetry operation $\mathcal{S}_2$ is given by 
\begin{equation}
    \mathcal{S}_2 = \Theta\{C_{2,[1\overline{1}0]}|\vec{c}/2\}
\end{equation}
which corresponds to a 180$^\circ$ rotation around the $[1\overline{1}0]$ crystallographic axis, a translation in the $z$ direction by half a unit cell, and a time reversal. 

Since the first symmetry operation maps magnetic and conduction layers to the ones $\vec{c}/2$ above, the exchange matrices of the top conduction layer are constrained by those of the bottom conduction layer. 
Suppose we had a situation where the coupling to the magnetic layer lying on the top and bottom faces of the unit cell $J_{fac}$ are different to the coupling to the middle magnetic layer $J_{mid}$. Considering only the bottom $X_1$ conduction atom lying at $z=1/4$ with a single orbital, the exchange portion of the Hamiltonian would be
\begin{equation}
    H^{\mathrm{Ex}}_{X_1} = \sum_{i, \delta} J_\delta \vec{S}_{i,\delta} \cdot c_{i,1,\alpha} \vec{\sigma}_{\alpha,\beta}c_{i,1,\beta}
\end{equation}
If we make the simplifying assumption that only 1 magnetic atom exists below and above the $X$ atoms (no difference to the exchange Hamiltonian in the $Q=[0,0,2/3]$ case), the exchange portion of the Hamiltonian becomes (with $\Psi^\dagger_\tau=[c^\dagger_{i,\tau,\uparrow}, c^\dagger_{i,\tau,\downarrow}]$)
\begin{equation}
    H^{\mathrm{Ex}}_{X_1} = \sum_{i, \delta} \Psi_1^\dagger\begin{bmatrix}
        0 & J_{fac}e^{-i2\pi Q_z\delta_{fac}} + J_{mid}e^{-i2\pi Q_z\delta_{mid}}  \\
        h.c.  & 0
    \end{bmatrix}\Psi_1
    \label{eq:hexx1}
\end{equation}
Since $Q$ is in units of the reciprocal lattice vector, and $\delta$ is given in units of lattice vectors, a factor of $2\pi$ arises in the exponent. 
Using the first symmetry $\mathcal{S}_1$, the spinor transformation matrix is given by 
\begin{equation}
    D^{1/2}(R_1) = e^{-\frac{1}{2} (-\frac{\pi}{3}) \hat{z}\cdot \vec{\sigma}} = \begin{bmatrix}
                                e^{i\frac{\pi}{6}} & 0 \\
                                0 & e^{-i\frac{\pi}{6}}
                                \end{bmatrix}
\end{equation}
The time reversal operation is defined as $\Theta = -i\sigma_y\mathcal{K}$ where $\mathcal{K}$ is the complex conjugation operator. The full transformation is then given by 
\begin{equation}
    \widetilde{U}_1 = \Theta D^{1/2}(R_1) = 
    \begin{bmatrix}
        0 & -e^{i\frac{\pi}{6}} \\ 
        e^{-i\frac{\pi}{6}} & 0
    \end{bmatrix}
    \mathcal{K}
\end{equation}
Applying this to the matrix portion of $H^{\mathrm{Ex}}_{X_1}$ yields $H^{\mathrm{Ex}}_{X_2}$ the spin-flip matrix elements for the top $X$ atom lying at $z=3/4$. From this we obtain 
\begin{equation}
\begin{aligned}
    &H^{\mathrm{Ex}}_{X_2} = \widetilde{U}_1 H^{\mathrm{Ex}}_{X_1} \widetilde{U}_1^\dagger =\\ 
    & \sum_{i, \delta} \Psi_2^\dagger\begin{bmatrix}
        0 & e^{-i\frac{2\pi}{3}}(J_{fac}e^{-i2\pi Q_z\delta_{fac}} + J_{mid}e^{-i2\pi Q_z\delta_{mid}})  \\
        h.c.  & 0
    \end{bmatrix}\Psi_2
\end{aligned}
\end{equation}
Substituting in $Q_z=2/3$, $\delta_{mid}=[0,0,1/2]$ and $\delta_{fac}=[0,0,0]$ yields 
\begin{equation}
\begin{aligned}
    H^{\mathrm{Ex}}_{X_2} &= \sum_{i, \delta} \Psi_2^\dagger\begin{bmatrix}
        0 & e^{-i\frac{2\pi}{3}}(J_{fac} + J_{mid}e^{-i2\pi/3})  \\
        h.c.  & 0
    \end{bmatrix}\Psi_2 \\
    &= \Psi_2^\dagger\begin{bmatrix}
        0 & J_{fac}e^{-i\frac{2\pi}{3}} + J_{mid}e^{-i\frac{4\pi}{3}}  \\
        h.c.  & 0
    \end{bmatrix}\Psi_2
\end{aligned}
\end{equation}
However, if we instead simply compute $H^{\mathrm{Ex}}_{X_2}$ for the top $X$ atom living at $z=3/4$ from the original Hamiltonian with separate couplings to the middle and facial layer, we would get 
\begin{equation}
    H^{\mathrm{Ex}}_{X_2} = \Psi_2^\dagger\begin{bmatrix}
        0 & J_{fac}e^{-i\frac{4\pi}{3}} + J_{mid}e^{-i\frac{2\pi}{3}}  \\
        h.c.  & 0
    \end{bmatrix}\Psi_2
\end{equation}
where since this is the top $X$ atom it couples instead to the magnetic atoms living at $\delta_{mid} = [0,0,1/2]$ and $\delta_{fac}=[0,0,1]$. This shows by symmetry that we cannot have separate real couplings to the facial and middle layers within this commensurate magnetic ordering, implying the development of complex valued coupling. 
The symmetry operation $\mathcal{S}_2$ likewise shows that $J_{fac}$ and $J_{mid}$ for the $X_1$ atom must be either equivalent, or complex conjugates of one another. The property of being complex conjugates is what allows the antisymmetric exchange coupling to be allowed by symmetry.

\section{Equivalence of DM interaction to phase anisotropy}
\label{app:exchange}
Introducing a DM style antisymmetric exchange term functions the same as defining the exchange coupling term for the magnetic layer below a conduction site to be the complex conjugate of the exchange coupling above a conduction site. This can easily be seen by substituting in the DM style antisymmetric exchange directly into the Hamiltonian in Eq.~\eqref{eq:SFwithDM} using the exchange tensors defined in Eq~\eqref{eq:DMtensorsdef}. From this, we get 
\begin{equation}
    \begin{aligned}
        & H_{X_1}^{\mathrm{Ex}} = \\
        & \sum_{i,\delta}\Psi_{i,1}^\dagger \begin{bmatrix}
                    0 & (J-iD)e^{-i\vec{Q}\cdot\vec{\delta}_{fac}}+(J+iD)e^{-i\vec{Q}\cdot\vec{\delta}_{mid}} \\ 
                    h.c. & 0
                 \end{bmatrix}\Psi_{i,1} \\
        & H_{X_2}^{\mathrm{Ex}} = \\
        & \sum_{i,\delta}\Psi_{i,2}^\dagger \begin{bmatrix}
                    0 & (J-iD)e^{-i\vec{Q}\cdot\vec{\delta}_{mid}}+(J+iD)e^{-i\vec{Q}\cdot\vec{\delta}_{fac}} \\ 
                    h.c. & 0
                 \end{bmatrix}\Psi_{i,2}
    \end{aligned}
\end{equation}
where $\Psi_{i,\tau}^\dagger = [c_{i,\tau,\uparrow}^\dagger, c_{i,\tau,\downarrow}^\dagger]$. If we redefine $J_k = \sqrt{J^2 + D^2}$ and $\delta_A = 2\tan^{-1}(D/J)$, then we recover a phase anisotropic description where $\widetilde{J}=J_ke^{i\delta_A/2}$. 

\bibliography{biblio}

\end{document}